\documentclass[twoside,twocolumn,9pt]{article}
\usepackage{extsizes}
\usepackage[super,sort&compress,comma]{natbib} 
\usepackage[version=3]{mhchem}
\usepackage[left=1.5cm, right=1.5cm, top=1.785cm, bottom=2.0cm]{geometry}
\usepackage{balance}
\usepackage{mathptmx}
\usepackage{sectsty}
\usepackage{graphicx} 
\usepackage{lastpage}
\usepackage[format=plain,justification=justified,singlelinecheck=false,font={stretch=1.125,small,sf},labelfont=bf,labelsep=space]{caption}
\usepackage{float}
\usepackage{fancyhdr}
\usepackage{fnpos}
\usepackage[english]{babel}
\usepackage{array}
\usepackage{droidsans}
\usepackage{charter}
\usepackage[T1]{fontenc}
\usepackage[usenames,dvipsnames]{xcolor}
\usepackage{setspace}
\usepackage[compact]{titlesec}
\usepackage{hyperref}
\usepackage{amsmath,amssymb}

\usepackage{epstopdf}

\definecolor{cream}{RGB}{222,217,201}

\begin{document}

\pagestyle{fancy}
\thispagestyle{plain}
\fancypagestyle{plain}{
\renewcommand{\headrulewidth}{0pt}
}

\makeFNbottom
\makeatletter
\renewcommand\LARGE{\@setfontsize\LARGE{15pt}{17}}
\renewcommand\Large{\@setfontsize\Large{12pt}{14}}
\renewcommand\large{\@setfontsize\large{10pt}{12}}
\renewcommand\footnotesize{\@setfontsize\footnotesize{7pt}{10}}
\makeatother

\renewcommand{\thefootnote}{\fnsymbol{footnote}}
\renewcommand\footnoterule{\vspace*{1pt}%
\color{cream}\hrule width 3.5in height 0.4pt \color{black}\vspace*{5pt}} 
\setcounter{secnumdepth}{5}

\makeatletter 
\renewcommand\@biblabel[1]{#1}            
\renewcommand\@makefntext[1]%
{\noindent\makebox[0pt][r]{\@thefnmark\,}#1}
\makeatother 
\renewcommand{\figurename}{\small{Fig.}~}
\sectionfont{\sffamily\Large}
\subsectionfont{\normalsize}
\subsubsectionfont{\bf}
\setstretch{1.125} 
\setlength{\skip\footins}{0.8cm}
\setlength{\footnotesep}{0.25cm}
\setlength{\jot}{10pt}
\titlespacing*{\section}{0pt}{4pt}{4pt}
\titlespacing*{\subsection}{0pt}{15pt}{1pt}

\fancyfoot{}
\fancyfoot[LO,RE]{\vspace{-7.1pt}\includegraphics[height=9pt]{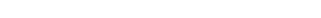}}
\fancyfoot[CO]{\vspace{-7.1pt}\hspace{13.2cm}\includegraphics{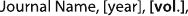}}
\fancyfoot[CE]{\vspace{-7.2pt}\hspace{-14.2cm}\includegraphics{head_foot/RF}}
\fancyfoot[RO]{\footnotesize{\sffamily{1--\pageref{LastPage} ~\textbar  \hspace{2pt}\thepage}}}
\fancyfoot[LE]{\footnotesize{\sffamily{\thepage~\textbar\hspace{3.45cm} 1--\pageref{LastPage}}}}
\fancyhead{}
\renewcommand{\headrulewidth}{0pt} 
\renewcommand{\footrulewidth}{0pt}
\setlength{\arrayrulewidth}{1pt}
\setlength{\columnsep}{6.5mm}
\setlength\bibsep{1pt}

\makeatletter 
\newlength{\figrulesep} 
\setlength{\figrulesep}{0.5\textfloatsep} 

\newcommand{\topfigrule}{\vspace*{-1pt}%
\noindent{\color{cream}\rule[-\figrulesep]{\columnwidth}{1.5pt}} }

\newcommand{\botfigrule}{\vspace*{-2pt}%
\noindent{\color{cream}\rule[\figrulesep]{\columnwidth}{1.5pt}} }

\newcommand{\dblfigrule}{\vspace*{-1pt}%
\noindent{\color{cream}\rule[-\figrulesep]{\textwidth}{1.5pt}} }

\makeatother

\twocolumn[
  \begin{@twocolumnfalse}
{\includegraphics[height=30pt]{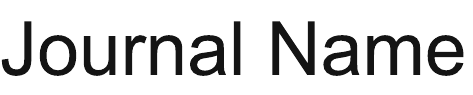}\hfill\raisebox{0pt}[0pt][0pt]{\includegraphics[height=55pt]{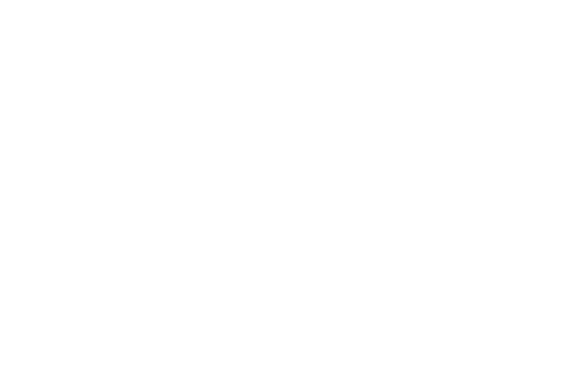}}\\[1ex]
\includegraphics[width=18.5cm]{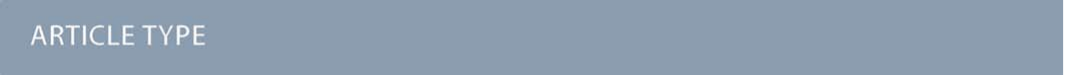}}\par
\vspace{1em}
\sffamily
\begin{tabular}{m{4.5cm} p{13.5cm} }

\includegraphics{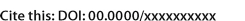} & \noindent\LARGE{\textbf{Hydrodynamic simulations of swimming
deformable cells  by localized surface activity$^\dag$
}} \\
\vspace{0.3cm} & \vspace{0.3cm} \\

 & \noindent\large{Johannes Pichler,\textit{$^{a}$} Jan Timo Bachmann,\textit{$^{a}$} and Andreas Z\"ottl$^{\ast}$\textit{$^{a}$}} \\

\includegraphics{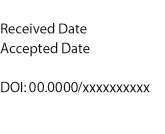} & \noindent\normalsize{Experiments have demonstrated that various eukaryotic cells, including immune cells, amoebae and fat body cells, can swim in viscous fluids while undergoing dynamic changes in cell shape. Here, we use a minimal model and coarse-grained hydrodynamic simulations to assess how locally induced non-reciprocal shape deformations generate cell swimming. Across a range of active surface-force strengths and frequencies, we find a universal, geometry-based scaling in which the swimming velocity increases quadratically with the resulting cell deformation amplitude. The resulting velocities are significant and comparable in order of magnitude to recent experimentally observed cell migration speeds in fluids. These findings suggest that non-reciprocal shape deformations could contribute to the motion of non-adhering cells swimming in viscous environments.
} \\

\end{tabular}

 \end{@twocolumnfalse} \vspace{0.6cm}

  ]

\renewcommand*\rmdefault{bch}\normalfont\upshape
\rmfamily
\section*{}
\vspace{-1cm}


\footnotetext{\textit{$^{a}$~Faculty of Physics, University of Vienna, Boltzmanngasse 5, 1090 Vienna, Austria; E-mail: andreas.zoettl@univie.ac.at}}





\section{Introduction}

Cell motility is a fundamental biological phenomenon that occurs across a broad range of organisms, length scales, and physical environments. For example, bacteria can actively swim through aqueous media and viscoelastic host body fluids using rotating helical flagella \cite{Lauga2009a,Elgeti2015}. 
Likewise, many unicellular eukaryotes such as flagellated algae and other marine planktonic organisms move by dynamically changing their shape. 
At these microscopic scales, locomotion occurs without inertia but is strongly constrained by viscous forces, and thus occurs at low Reynolds number 
 where
 non-reciprocal periodic deformations enable swimming of microorganisms \cite{Lauga2009a,Elgeti2015,Shapere1989} as a consequence of Purcell’s scallop theorem \cite{Purcell1977}.


Mammalian cells can also actively migrate within the body. Particularly important examples include immune cells, whose migration enables immune surveillance and inflammatory responses \cite{Kameritsch2020}, and cancer cells, whose dissemination can lead to metastasis \cite{Friedl2011}. In addition, sperm cells swim through reproductive fluids and mucus to reach the oocyte \cite{Gaffney2011}. In contrast to sperm, however, most mammalian cells are generally studied as crawling cells, and their mode of migration depends strongly on the mechanical and geometrical properties of their local environment. For example, cells can migrate in a mesenchymal mode when close to a substrate, involving adhesion-dependent traction forces transmitted to the extracellular matrix, or in an amoeboid mode, which is characterized by weaker or even an absence of adhesion 
\cite{Paluch2016}. 

With the exception of sperm cells, it remains unclear to what extent mammalian cells exploit genuine swimming motility within the body, for example in body fluids or weakly structured fluid environments. To address this question, cells have been studied \textit{in vitro} in simple liquids, such as aqueous media, where they cannot use a solid or fibrous substrate to generate conventional traction forces. 
Swimming has been reported for \textit{Dictyostelium} amoebae \cite{Barry2010,Bae2010,Howe2013} and for different leukocyte types \cite{Barry2010,ONeill2018,Aoun2020}. Moreover, recent work has provided evidence that adipocytes, or fat body cells, can move \textit{in vivo} within the hemolymph of \textit{Drosophila} pupae and contribute to wound healing \cite{Franz2018,Andrieu2025}. Hemolymph is a relatively simple viscous body fluid, with viscosity only a factor of $\approx 1.3$ higher than those of water \cite{Zabihihesari2018}, and therefore offers a setting in which adhesion-based traction to a rigid substrate is expected to not play  a significant role. These observations raise the question of how cells generate directed motion when no conventional substrate is available.

Migrating cells commonly polarize 
and exhibit substantial activity of the actin cortex, 
often leading to
pronounced shape changes and 
rearward flows of actin and membrane-associated components
beneath the cell surface \cite{CallanJones2016}.
One possible explanation how this translates into swimming in simple fluids is membrane treadmilling: a rearward tangential flow at the cell surface transfers momentum to the surrounding fluid and propels the cell forward. This mechanism has been implicated in swimming lymphocytes \cite{Aoun2020} and genetically modified macrophages \cite{ONeill2018}. It is closely related to the classical squirmer model, in which a sphere swims through a viscous fluid by imposing a tangential surface-velocity field, without requiring changes in its overall shape \cite{Ishikawa2024}.

A potential complementary mechanism is propulsion through non-reciprocal cell-shape changes. In contrast to flagella-waving microorganisms, cells  including \textit{Dictyostelium} amoebae and fat body cells, undergo highly dynamic deformations of the entire cell without relying on external appendages \cite{Barry2010,Bae2010,Franz2018,Andrieu2025}. Whether  shape-based swimming mechanisms contribute substantially to the locomotion of those cells in fluid environments remains an important open question.

Theoretical and computational studies have addressed how cellular activity and shape changes can generate cell migration in a range of settings, including three-dimensional matrices, two-dimensional substrates, and viscous fluids \cite{Callan-Jones2022,Merino-Casallo2022,Alonso-Matilla2025}. For swimming in a viscous fluid, the central physical ingredient is the hydrodynamic coupling between a deforming cell surface and the surrounding medium, as for other shape-changing microswimmers. Cells, however, are substantially more complex than idealized swimmers 
with a rich coupling between intracellular active processes, the mechanical properties of the cell surface, and the intra- and extracellular fluids \cite{Yamada2019}.

A variety of hydrodynamic models have therefore been developed to investigate how intracellular activity can produce cell swimming. These include models based on active surface flows \cite{Mietke2019,Gertack2026}, myosin-independent propulsion mechanisms \cite{Schmidt2025}, and molecular paddling driven by membrane-associated processes \cite{Aoun2020}. 
The relation between cyclic shape changes and propulsion has been investigated for general swimmer geometries \cite{Farutin2013,Moure2016}, as well as for specific deformation modes such as blebbing \cite{Strychalski2013,Lim2013,Alonso-Matilla2026}. Other approaches have considered shape changes driven by actin polymerization \cite{Schmidt2026}, intracellular actomyosin dynamics coupled to cell shape and surface flows \cite{Farutin2019}, and more general mechanochemical feedback mechanisms \cite{Campbell2018}. Related active-droplet models describe self-propulsion mediated by active flows at fluid interfaces \cite{Whitfield2016,Marth2015,Tjhung2012,Giomi2014}, while active-nematic models have been coupled to cell deformation to study the interplay between internal active stresses and morphology \cite{Ruske2021}. Comparisons among active droplets, vesicles, and solid active particles further highlight the importance of the mechanical character of the interface for self-propulsion \cite{Kree2025}.

Triangulated-surface models provide a useful computational framework for resolving the mechanics of deformable cell membrane and cortex.
When coupled to a hydrodynamic solvent, they allow the interplay between surface elasticity, thermal fluctuations, and fluid-mediated interactions to be investigated explicitly. Various numerical techniques, such as multiparticle collision dynamics (MPCD) \cite{Kapral2008,Gompper2009} or dissipative particle dynamics (DPD) \cite{Espanol2017} provide mesoscopic simulation approaches that naturally include hydrodynamic interactions and thermal noise. For example, MPCD has previously been used to study the deformation and dynamics of passive vesicles and red blood cells, see e.g.\ Refs.~\cite{Noguchi2004,Noguchi2005,Peltomaki2013}.
Furthermore, MPCD had been proven very successful to study the dynamics of various shape-deforming microswimmers \cite{Zottl2020} such as sperm cells \cite{Elgeti2010}, active polymers \cite{ClopesLlahi2022,vanSteijn2024,Sappl2025}, trypanosomes \cite{Babu2012}, bacteria \cite{Hu2015,Zottl2019,Martin2025} and chemically powered vesicles \cite{Gupta2015}.
In addition it had been heavily used to model surface-flow driven locomotion through squirmer models, see e.g. \cite{Downton2009a,Goetze2010,Zottl2012,Zottl2014,Zottl2018}.

Here, to investigate the swimming dynamics of coarse-grained actively deforming cells, we introduce a minimal cell model consisting of an actively deformed  triangulated surface coupled to an MPCD fluid. The cell surface is based on a tethered-membrane description with bond-stretching and bending elasticity, while allowing changes in surface area. To generate active shape changes, we apply localized force-dipole pairs to selected surface nodes arranged in a triangular actuation geometry. This construction provides a minimal representation of localized cortical activity, such as actomyosin-generated forces, while retaining the elastic response of the cell surface and the hydrodynamic coupling to the surrounding fluid.


\section{Methods}
We model the cell as a deformable, closed elastic surface represented by a triangulated mesh, following approaches previously employed to describe passive deformable capsules and red blood cells \cite{Fedosov2014,Guckenberger2017}. The triangulated surface provides a discrete representation of the cell boundary while allowing local changes in cell shape and surface area in response to elastic and active forces.
For simplicity, both the cell interior and the exterior medium is modeled as a Newtonian fluid consisting of the same viscosity.
We constrain the cell volume to remain approximately constant, whereas the surface area is allowed to vary locally under the action of the active forces introduced below. The intra- and extracellular fluids are coupled to the triangulated surface through a no-slip boundary condition, such that fluid motion at the membrane follows the local motion of the surface nodes.
This imposed boundary condition is 
similar as in various previous amoeboid swimming models \cite{Farutin2013,Strychalski2013,Campbell2018}, and in contrast to active droplet models of cells which allow tangential  flow at the cell surface and do not necessarily need shape deformation to swim (see e.g.\ \cite{Whitfield2016,Marth2015,Tjhung2012,Giomi2014}).
We neglect here further hydrodynamic mechanisms that may contribute to motility in real cells. These include, for example, membrane fluidity \cite{Sorichetti2026} and membrane-associated surface flows \cite{ONeill2018,Aoun2020}, radial flows and intra-extracellular fluid exchange across the cell surface \cite{Stroka2014,Taloni2015}, and local osmotic-pressure gradients associated with bleb formation \cite{Alonso-Matilla2025}.


\subsection{Multiparticle collision dynamics}

We account for hydrodynamic interactions using multiparticle collision dynamics (MPCD), a particle-based mesoscale simulation method that reproduces the behavior of a fluctuating Newtonian fluid \cite{Malevanets1999,Gompper2009}. The intracellular and extracellular fluids are represented by a total of $N_f$ effective point-like fluid particles of mass \(m_f\) at fixed temperature $T$. Hydrodynamic behavior emerges from the repeated application of two steps, namely ballistic streaming of the fluid particles and local momentum-conserving collisions in cubic collision cells of cell length $a$ \cite{Malevanets1999}.

Initially, the  fluid particles are distributed randomly in a cubic simulation domain with volume \(V_f=N_a^3a^3\), where \(N_a=60\) is the number of collision cells along each Cartesian direction. The total fluid particle number is \(N_f=N_\xi N_a^3=2.16\times10^6\), where \(N_\xi=10\) is the mean number of fluid particles in a collision cell of volume \(a^3\). 
Initial particle velocities, \(\mathbf{v}_i^f(0)\), are sampled independently from a Gaussian distribution with zero mean and standard deviation \(\sqrt{k_BT/m_f}\). Since the fluid initially may carry a small net momentum, we subtract the mean drift velocity \(\mathbf{v}_d^f=\sum_{i=1}^{N_f}\mathbf{v}_i^f /N_f\) from all particle velocities before we start the actual simulation. The initial total fluid momentum is therefore exactly zero.

Eventually, during the streaming step, each fluid particle \(i = 1,\dots,N_f \) moves ballistically for a time interval \(\Delta t\), such that its position is updated according to
\begin{equation}
    \mathbf{r}_i^f(t+\Delta t)
    =
    \mathbf{r}_i^f(t)
    +
    \mathbf{v}_i^f(t)\Delta t,
    \label{eq:stream}
\end{equation}
where \(\mathbf{r}_i^f(t)\) and \(\mathbf{v}_i^f(t)\) denote the position and velocity of fluid particle \(i\), respectively, at time $t$. 

Before each collision step, fluid particles are sorted into the cubic collision cells.
The collision cell grid is shifted by a random vector, whose Cartesian components are chosen uniformly from the interval \([-a/2,a/2]\). This random grid shift restores Galilean invariance and reduces artificial correlations caused by repeated collisions on a fixed grid for small collision times $\Delta t$ \cite{Gompper2009}.

Within each collision cell, particles exchange momentum through a stochastic MPCD collision rule
using an Anderson-thermostatted MPCD collision scheme \cite{Gompper2009}
\begin{equation}
    \mathbf{v}_i^f(t+\Delta t)
    =
    \mathbf{v}_{\mathrm{c}}^f(t)
    +
    \delta \mathbf{v}_i^r(t)
    \label{eq:coll}
\end{equation}
For a collision cell containing \(N_c^f\) fluid particles, the center-of-mass velocity is \(\mathbf{v}_{\mathrm{c}}^f = \sum_{i=1}^{N_c^f}\mathbf{v}_i^f / N_c^f \),
and collisions are modeled by setting random relative velocities as
$\delta \mathbf{v}_i^r(t) = \mathbf{v}_i^r(t) - \langle \mathbf{v}^r(t) \rangle$.
The components of $\mathbf{v}_i^r$ are drawn from a Gaussian Maxwell--Boltzmann distribution with zero mean and standard deviation $\sqrt{k_BT/m_f}$
and subtracting the mean random drift  $\langle \mathbf{v}^r(t) \rangle$ ensures momentum conservation at the cell level, which is
essential for the emergence of hydrodynamic interactions on length scales larger than the collision-cell size.

We use the collision-cell size \(a\), fluid-particle mass \(m_f\), and thermal energy \(k_{\mathrm{B}}T\) as simulation units, setting \(a=m_f=k_{\mathrm{B}}T=1\). Time is measured in units of \(\tau=\sqrt{m_fa^2/k_{\mathrm{B}}T}\), and velocities are measured in units of \(v_0=a/\tau=\sqrt{k_{\mathrm{B}}T/m_f}\), following standard MPCD conventions \cite{Padding2006}. The collision interval \(\Delta t\), together with the mean collision-cell occupancy \(N_\xi\), determines the dynamic viscosity \(\eta\) of the MPCD fluid \cite{Gompper2009,Kapral2008}. We use \(\Delta t=0.01\,\tau\), which, for \(N_\xi=10\), yields a fluid viscosity of approximately \(\eta\simeq75\,m_f\,\tau^{-1}a^{-1}\) \cite{Gompper2009,Kapral2008}.

\begin{figure}[b]
\includegraphics[width=\columnwidth]{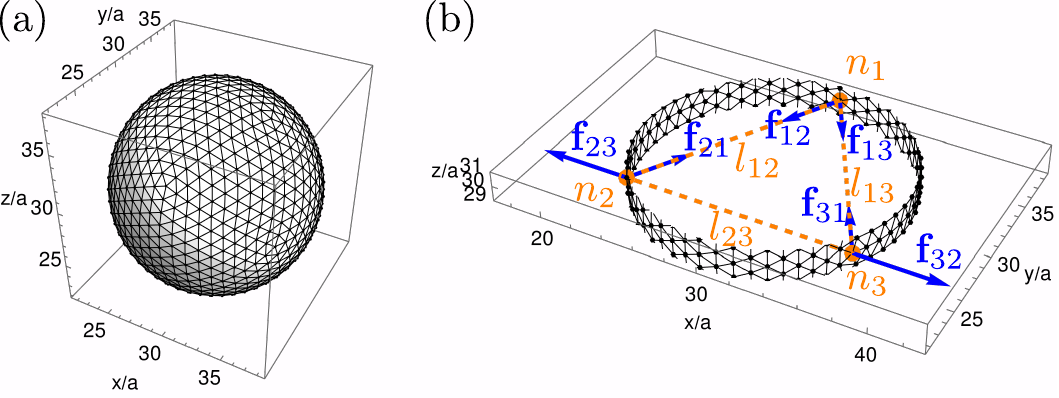}
\caption{\label{fig:1} (a) Tethered membrane model for an active cell triangulated into $N_b=1002$ nodes. (b) Cut of the cell through its equator. It becomes active by applying time-periodic force pairs $\mathbf{f}_{ij}^a=-\mathbf{f}_{ji}^a$ onto three predefined nodes $n_i$ located at the cell equator initially forming an equilateral triangle separated by distances $l_{ij}^0$. This results in time-dependent distances $l_{ij}$ and leads to the deformation of the entire cell and cell swimming in $y$ direction.}
\end{figure}

\subsection{Mechanical cell model}
The cell is modeled by a triangulated surface that encloses intracellular fluid modeled by MPCD fluid particles. 
We model the surface as a 'tethered membrane' \cite{Kantor1987} 
using Delaunay triangulation to construct the cell surface containing $N_b=1002$ nodes (beads) of mass $m_b=10m_f$, connected by $N_e=3000$  edges (bonds) forming a discretized sphere, see Fig.~\ref{fig:1}(a).
This construction defines the equilibrium bond lengths $l_{0,ij}=l_0\pm \Delta l_0$ between neighboring nodes $i$ and $j$ with mean equilibrium bond length  $l_0$ and respective standard deviation $\Delta l_0 \approx 0.1 l_0$.
In our work we set $l_0 \equiv 1a$, resulting in an equilibrium radius of the spherical cell of $R_0=8.28a$.

We allow the surface bonds to stretch around their equilibrium lengths by introducing a harmonic spring potential
$U_\text{s} = \sum_{\langle i,j \rangle} U_\text{s}^{ij}$
where
$\langle i,j \rangle$ are all bonds between nodes $i$ and $j$,
with
\begin{equation}
    U_\text{s}^{ij}  = \frac{k_\text{s}}{2} \left( r_{ij} - l_{0,ij} \right)^2
    \label{eq:Ubond}
\end{equation}
where $r_{ij} = |\mathbf{r}_{ij}|$ is the length of the separation vector $\mathbf{r}_{ij} = \mathbf{r}_i-\mathbf{r}_j$ of two neighboring nodes located at $\mathbf{r}_i$ and $\mathbf{r}_j$,  and $k_\text{s}$
is the bond stiffness which we set  to $k_\text{s}=10k_BT/a^2$.
To limit minimum and maximum bond extension to $l_\text{min} < r_{ij} <l_\text{max}$  we use along with the bond potential a Stillinger-Weber potential \cite{Stillinger1985,Noguchi2005}
consisting of an attractive and repulsive part between bonds which exceed a distance $l_{c,0}$ or are below a value $l_{c,1}$, respectively.
It can be written as
    $U_\text{SW} = \sum_{\langle i,j \rangle} U_\text{SW}^{ij}$
with
\begin{equation}
U_\text{SW}^{ij} = \begin{cases} k_{SW} \frac{1}{l_\textrm{max} - r_{ij}} \exp\left\{ \frac{1}{l_{c,0} - r_{ij}} \right\} & \text{for } r_{ij} > l_{c,0} \\ k_{SW} \frac{1}{ r_{ij}-l_\textrm{min}} \exp\left\{ \frac{1}{  r_{ij} - l_{c,1}} \right\} & \text{for } r_{ij} < l_{c,1} \\ 0 & \text{otherwise}
\label{eq:USW}
\end{cases}
\end{equation}
We use parameters previously used for tethered membrane models \cite{Noguchi2005}, \textit{i.e.}~$k_{SW} = 80a k_BT$, $l_\textrm{max}=1.33a$, $l_\textrm{min}=0.67a$, $l_{c,0}=1.15a$ and $l_{c,1}=0.85a$.
For the harmonic regime the shear elastic modulus $\mu$ of the cell surface is linearly related to the spring constant as \cite{Seung1988,Peltomaki2013} $\mu=\sqrt{3/16}k_\text{s}$.

Bending rigidity of the surface is introduced similar as in previous implementations for passive cells \cite{Dasanna2024} by discretizing the Helfrich bending energy $U_\text{b}=2\kappa\int H^2\, \mathrm{d}S$ integrated over the surface $S$, where $\kappa$ is the bending modulus and $H$ is the mean of the two inverse principle radii of curvature \cite{Guckenberger2017}. 
The discretized bending energy can be written as \cite{Gompper1996}
\begin{equation}
    U_\text{b}= \frac{\kappa}{2}\sum_i \frac{1}{\sigma_i}\left[\sum_{j \in \mathcal{N}_i} \frac{\sigma_{ij}\mathbf{r}_{ij}}{r_{ij}} \right]^2
    \label{eq:Ubend}
\end{equation}
with the help of defining a dual lattice,
where $\mathcal{N}_i$ is the set of nodes connected to node $i$, $\sigma_{ij} = r_{ij}(\cot\vartheta_{1,ij} + \cot\vartheta_{2,ij})$ with $\vartheta_{1,ij}$ and $\vartheta_{2,ij}$ being 
the angles opposite to edge $\langle ij\rangle$ in the triangles containing nodes $j-1$ and $j+1$,
and $\sigma_i=\frac{1}{4}\sum_{j \in \mathcal{N}_i} \sigma_{ij}r_{ij}$ is the area in the dual lattice of node $i$
 \cite{Gompper1996,Guckenberger2016}.
We keep in our simulations the elastic parameter  fixed to $\kappa=300k_BT$,
allowing for a well-balanced competition between bond stretching and bending when active forces are applied,
quantified by the dimensionless F\"oppl-von K\'arm\'an number \cite{Kantor1987} $\gamma=4\mu R_0^2/\kappa\approx 4.0$.

 While we allow the bonds and thus the total surface area to stretch, we keep the cell volume constant
 by applying a volume potential
 \begin{equation}
    U_V= \frac{k_V}{2}(V-V_0)^2
    \label{eq:UV}
 \end{equation}
comparing the actual cell volume $V$ with the equilibrium cell volume $V_0$ and depending on the magnitude of  $k_V$, which is linearly related to the elastic bulk modulus $\kappa_V$ \textit{via} $\kappa_V=V_0 k_V \approx 2.4\times10^3 a^3 k_V $.
We use $k_V=10k_BTa^{-6}$ which ensures, together with the fixed fluid pressure and fixed number of intra- and extracellular fluid particles, for all our simulations negligible cell volume fluctuations $\Delta V/V_0<0.1\%$ with $\Delta V =V-V_0$.

The total passive surface force  $\mathbf{f}_i^p$ on each bead $i$ can then be computed from the potentials as
$\mathbf{f}_i^p = -\boldsymbol{\nabla}_i(U_s+U_{SW}+U_b+U_V)$.




\subsection{Active cell deformations}
So far we modeled the cell surface as passive.
To establish a very simple model of localized cell activity, we assume that activity generated in the cytoskeleton  is transmitted locally to only a few cell surface nodes.
We employ here the simplest possible form, realized by three dynamic active force dipoles located at fixed positions within the cell surface,
forming a triangle anchored to the equator of the initially spherical cell, see Fig.~\ref{fig:1}(b).
In our case the triangle points are three fixed surface nodes with indices  $n_1$, $n_2$ and $n_3$, 
allowing for a direct coupling of surface and activity.
We employ time-periodic forces to the nodes $n_i$ \emph{via} three force pairs \cite{Rizvi2018}
\begin{equation}
    \mathbf{f}_{n_in_j}^a(t) = -\mathbf{f}_{n_jn_i}^a(t) =  f \sin(\omega t + \alpha_{ij}) \mathbf{e}_{n_in_j}
    \label{eq:fact}
\end{equation}
with $n_i \ne n_j$,  $\mathbf{e}_{n_in_j}=(\mathbf{r}_{n_i}-\mathbf{r}_{n_j})/|\mathbf{r}_{n_i}-\mathbf{r}_{n_j}|$ and $f$ and $\omega$ being the imposed active force amplitude
and angular frequency, respectively.
The $\alpha_{ij}\equiv\alpha_{ji}$ are the phase differences between the different actuation directions, where
we chose $\alpha_{12}=\alpha_{13}=0$ 
to ensure symmetric actuation \cite{Rizvi2018},
and a phase shift $\alpha_{23} \equiv \alpha \neq 0$.
Thus, only three nodes are active:  $\mathbf{f}_{n_1}^a=\mathbf{f}_{n_1n_2}^a+\mathbf{f}_{n_1n_3}^a$, 
$\mathbf{f}_{n_2}^a=\mathbf{f}_{n_2n_1}^a+\mathbf{f}_{n_2n_3}^a$, $\mathbf{f}_{n_3}^a=\mathbf{f}_{n_3n_1}^a+\mathbf{f}_{n_3n_2}^a$, and 
$\mathbf{f}_{i}^a=0$ for $i\notin \{n_1,n_2,n_3\}$.
Note that a simple model consisting of only three hydrodynamically interacting beads, i.e.\ without coupled to an elastic surface, had been shown to result in non-reciprocal motion,
see e.g.\ Refs.~\cite{Earl2007,Rizvi2018,Ziegler2019}.
This is possible because two degrees of freedom are sufficient to realize non-reciprocal motion,
manifested by a finite area in shape space for periodically deforming microswimmers \cite{Purcell1977,Shapere1989}.

In our model, the three active nodes $n_i$ are  initially separated by distances $l_{12}(0)=14.47a$, $l_{13}(0)=14.47a$ and $l_{23}(0)=14.09a$,
thus approximately forming an equilateral triangle.
When coupled to the active triangle, the surface deforms
and, depending on the parameters, may induce strong, heterogeneous cell deformations, as discussed below.

We further note that in our system
the total force and torque within the cell vanish, $\sum_i(\mathbf{f}_i^p+\mathbf{f}_i^a)=0$ and $\sum_i(\mathbf{r}_i \times(\mathbf{f}_i^p+\mathbf{f}_i^a))=0$.
Further, zero net force and and torque also applies on the passive and active contributions independently:
$\sum_i\mathbf{f}_i^p=0$ and $\sum_i(\mathbf{r}_i \times \mathbf{f}_i^p)=0$, and 
$\sum_i\mathbf{f}_i^a=0$ and $\sum_i(\mathbf{r}_i \times \mathbf{f}_i^a)=0$.
Thus, in the absence of hydrodynamic
interactions  the induced deformations would not lead to any net motion, as expected for an overall force- and torque-free cell.

\subsection{Cell-Fluid interactions}
All fluid particles which are initially inside or outside of the cell, represent for the entire simulation the intracellular and extracellular fluid, respectively,  we thus model the cell surface as impermeable.
When extracellular and intracellular fluid particles hit a cell surface triangle they are bounced back and exchange momentum with the triangle beads, very similar as previously realized with MPCD \cite{Noguchi2005}.
First, in the streaming step, whenever fluid particle $i$ with velocity $\mathbf{v}_i^f$ hits a surface triangle $j$  either from inside or outside the cell, it exchanges momentum with the  nodes of triangle $j$ using a bounce back rule.   Following Ref.~\cite{Noguchi2005}, for simplicity the momentum change of the fluid particle is distributed equally to the three surface triangle nodes and the fluid particle velocity is updated according to  \cite{Noguchi2005}
\begin{equation}
    {\mathbf{v}_i^f}' = \mathbf{v}_i^f - \frac{2m_t}{m_f+m_t}(\mathbf{v}_i^f-\mathbf{v}_j^t)
    \label{eq:ia1}
\end{equation}
where $\mathbf{v}_j^t$ is the mean velocity of the three nodes belonging to triangle $j$, and $m_t=3m_b$ is the triangle mass.
Accordingly, the velocity of the triangle is updated to
\begin{equation}
    {\mathbf{v}_j^t}' = \mathbf{v}_j^t + \frac{2m_f}{m_f+m_t}(\mathbf{v}_i^f-\mathbf{v}_j^t)
    \label{eq:ia2}
\end{equation}
and the momentum change is distributed equally to the three triangle nodes.
Second, the surface nodes take part in the collision step, which updates the node velocities $\mathbf{v}_i$ to
\begin{equation}
    \mathbf{v}_i(t+\Delta t)
    =
    \mathbf{v}_{\mathrm{c}}(t)
    +
    \mathcal{R}(\mathbf{v}_i(t)),
    \label{eq:coll2}
\end{equation}
where \(\mathbf{v}_{\mathrm{c}} = (m_f\sum_{i=1}^{N_c^f}\mathbf{v}_i^f + m_b\sum_{i=1}^{N_c^b}\mathbf{v}_i)/ (m_fN_c^f+m_bN_c^b) \)
is the center-of-mass velocity in the cell, which for node-filled cells is also used to update fluid velocities in Eq.~(\ref{eq:coll}),
and $N_c^b$ is the number of beads in the collision cell.
Overall this models a no-slip boundary condition at the cell surface
\cite{Gompper2009}.

\subsection{Simulation procedure}
We perform  hybrid MPCD-MD simulations where fluid and cell dynamics are coupled:
In the streaming step the intramolecular forces   on the nodes, calculated from the potentials, Eq.~(\ref{eq:Ubond})-(\ref{eq:UV}), and active forces, Eq.~(\ref{eq:fact}), are evolved using a Velocity-Verlet algorithm for 10 MD time steps with time interval $\delta t = \Delta t/10 = 10^{-3}\tau$.
Subsequently the fluid particles stream for a time interval $\Delta t$, Eq.~(\ref{eq:stream}), where they may interact with the surface and exchange momentum with a cell triangle, Eqs.~(\ref{eq:ia1}) and (\ref{eq:ia2}).
After the random grid shift is performed, the collision step updates fluid and cell node velocities using Eqs.~(\ref{eq:coll}) and (\ref{eq:coll2}).

As discussed below, we vary $\alpha$, $f$ and $\omega$ to investigate the deformation and swimming behavior of our model cells
while keeping the passive cell properties fixed for the different activity patterns.
In total we perform 48 independent simulation runs for each parameter set. 
Each simulation run we  simulate for $10^5$ MPCD time steps, and thus for $10^6$ MD time steps.
The total simulation time is thus $1000\tau$, which allows us to simulate up to 10 force oscillation periods
for our fastest oscillation period $\omega=2\pi/100 \tau^{-1}$.


\begin{figure*}[tbh]
\centering
\includegraphics[width=.93\textwidth]{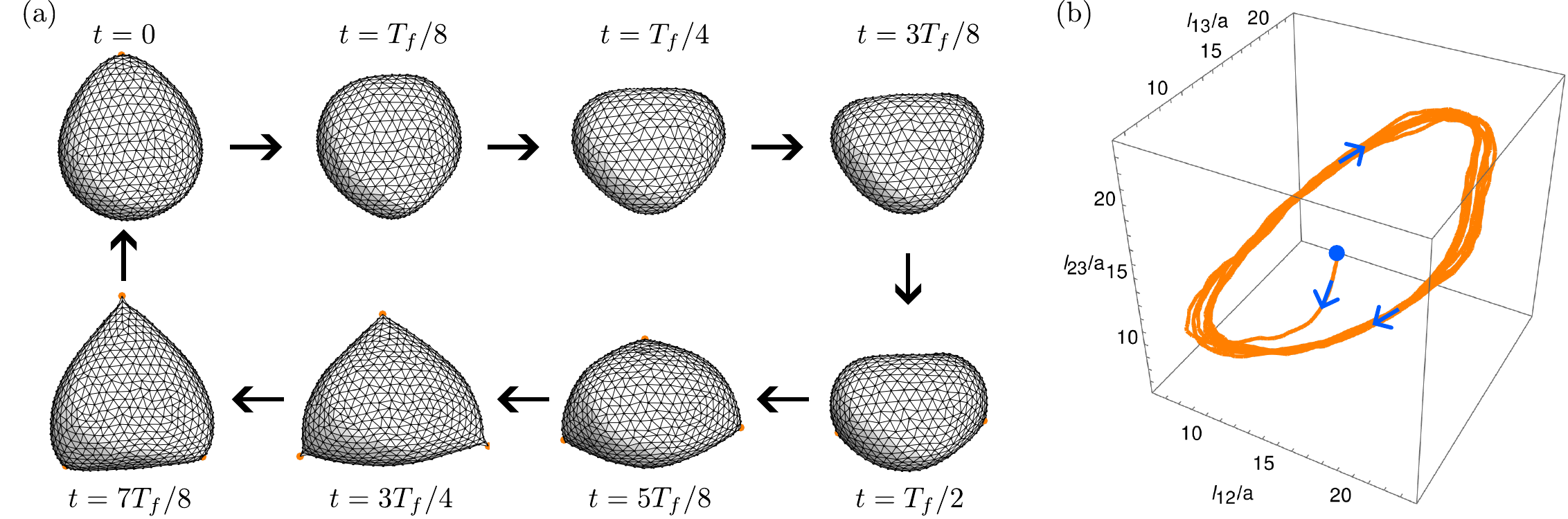}
\caption{\label{fig:2} (a) Periodic shape deformation of the entire cell in the steady periodic deformation regime, shown over one force actuation period $T_f=100\tau$ for force amplitude $f=800k_BT/a$ and phase difference $\alpha=\pi/2$. The orange dots indicate the points on the surface where the forces are acting on.
(b) Corresponding trajectory of the force triangle distances ($l_{12}$, $l_{13}$, $l_{23}$) for the entire simulation time demonstrating periodic deformation after initial transient. The starting point is indicated in blue, the arrows depict the time evolution.}
\end{figure*}

\section{Results}

\subsection{Cyclic cell deformation and swimming}
 We first investigate how the localized active actuation leads to shape changes of the entire cell.
 After a short initial transient, the cell deformations become time-periodic when the periodic actuation from Eq.~(\ref{eq:fact}) is applied. Figure~\ref{fig:2}(a) illustrates the resulting deformation pattern for force phase shift $\alpha=\pi/2$ and forcing period \(T_f = 100\,\tau\), with \(T_f = 2\pi/\omega\). The cell undergoes substantial shape changes over a cycle, with the largest deformations localized near the active nodes where forces are applied. Consistently, Fig.~\ref{fig:2}(b) shows that the imposed periodic forces \(f_{12}\), \(f_{13}\), and \(f_{23}\) give rise to a periodic limit-cycle dynamics of the pairwise distances \(l_{ij}\) between the active nodes \(n_i\)
 where the deformation period coincides with the actuation period $T_f$.
 
We note that, to remain in the Stokesian regime, we restricted our parameter choices to ensure a sufficiently small Reynolds number,
$
\mathrm{Re} = \frac{v_d R_0 \rho}{\eta} \lesssim 0.02,
$
where \(v_d \approx \epsilon / T_f \lesssim 0.02v_0 \) is a characteristic surface deformation speed (deformation amplitude $\epsilon$ is introduced below)
and the largest fluid velocity scale in our system,
and \(\rho = N_\xi m_f a^{-3}\) is the fluid density.
Furthermore, to model quasi-incompressible fluids, the Mach number $\textrm{Ma}=v_d / c_f$ needs to be sufficiently small, where $c_f=\sqrt{(5/3)k_BT/m_f}$ is the speed of sound \cite{Padding2006,Gompper2009}.
Fluid compressibility effects typically scale with $\textrm{Ma}^2$ \cite{Guyon2005,Padding2006}, which are for our system very small, $\textrm{Ma}^2\approx 2.4\cdot 10^{-4}$, because of the slow cell surface actuation speed $v_d$.

\begin{figure*}[tbh]
\centering
\includegraphics[width=0.9\textwidth]{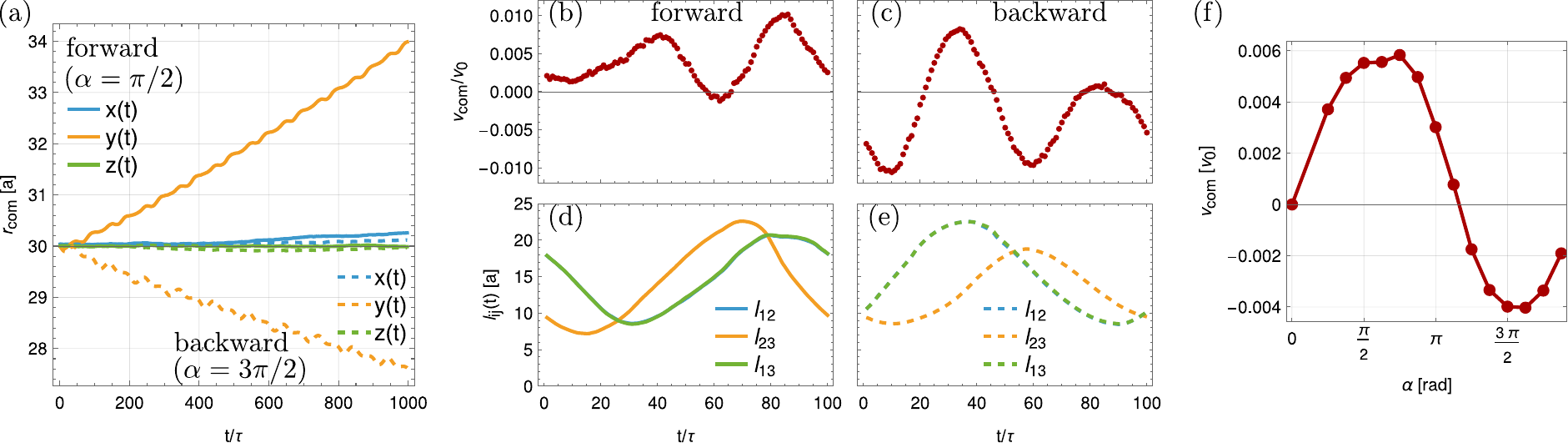}
\caption{\label{fig:3} (a) Center of mass trajectory $\mathbf{r}_\textrm{com}(t)=(x(t),y(t),z(t))$ for a forward swimming cell with $\alpha=\pi/2$ and a backward swimming cell with $\alpha=3\pi/2$ swimming in $+y$ and $-y$ direction, respectively, using active force actuation strength $f=800k_BT/a$ and frequency $2\pi/T_f \tau^{-1}$ with forcing period $T_f=100\tau$.
(b,c) Corresponding center of mass velocity $v_\textrm{com}(t)$ in $y$ direction for the time of a stroke cycle for forward and backward swimming cell. 
(d,e) Corresponding evolution of active triangle lengths $l_{ij}$ between the actuation nodes for forward and backward swimming.
(f) Dependence of the center of mass velocity $v_\textrm{com}(t)$ on the force actuation phase difference $\alpha$ for $f=1200k_BT/a$ and $T_f=125\tau$.
All shown curves are averages over 48 independent realizations.
}
\end{figure*}

\begin{figure}[bth]
\includegraphics[width=\columnwidth]{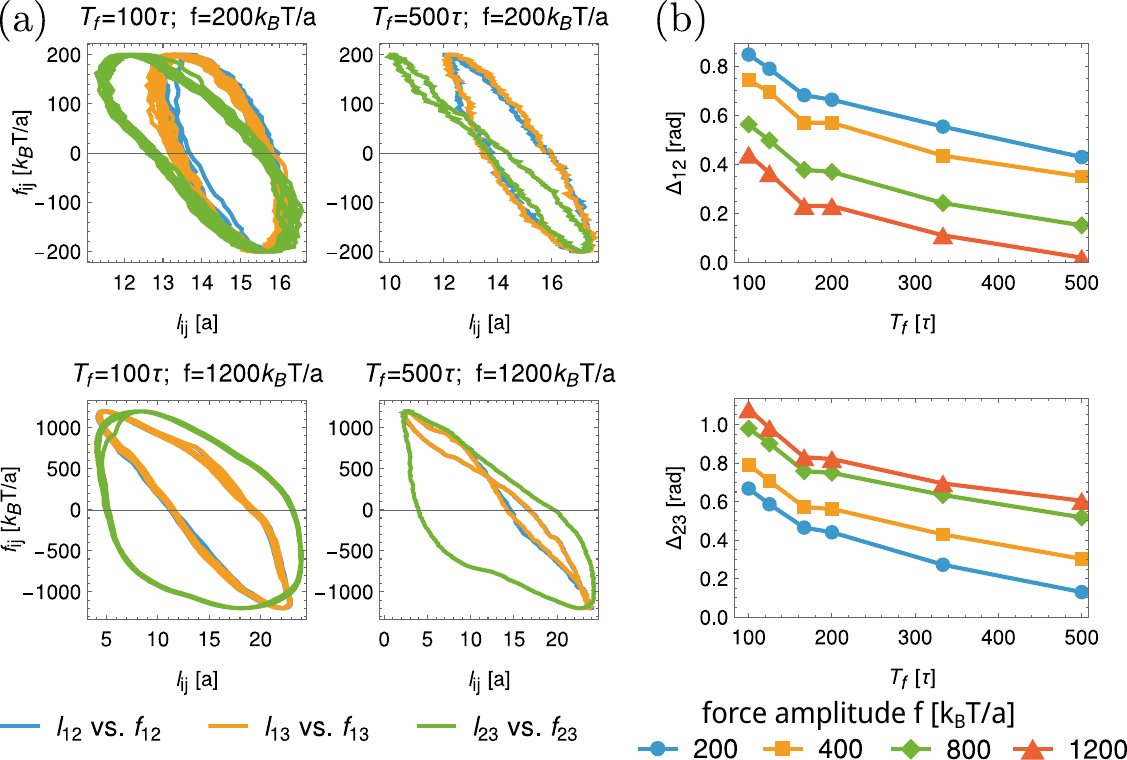}
\caption{\label{fig:4} (a) Dynamics of $f_{ij}-l_{ij}$ state space, showing the out-of phase response of the cell \textit{via} its triangle lengths $l_{ij}$ to the sinusoidal forcing $f_{ij}$ for different combinations of forcing amplitude $f$ and period $T_f$.
(b) Fitted  force-length phase shifts $\Delta_{12}$ and $\Delta_{23}$ depending on force period $T_f$ for different force actuation amplitudes $f$. }
\end{figure}

To determine whether the periodic deformations generate net locomotion, we monitor the trajectory of the  center of mass of the cell computed from the surface nodes,
\(
\mathbf{r}_{\mathrm{com}}(t) = \sum_{i=1}^{N_b}\mathbf{r}_i(t)/N_b.
\)
As shown in Fig.~\ref{fig:3}(a), for \(\alpha=\pi/2\) (orange curve) the cell exhibits a finite net displacement along the positive \(y\)-direction. 
The direction of motion is consistent with the symmetry of the actuation scheme (Fig.~\ref{fig:1}(b)).
Notably, reversing the phase to \(\alpha=-\pi/2\) inverts the swimming direction, leading to propulsion along negative \(y\) direction, yet resulting in a smaller net displacement (orange dashed curve) compared to forward swimming.
The reason is that forward and backward swimming for $\alpha=\pm\pi/2$ lead to different deformation pattern which do not coincide under time reversal of one of the two.
Furthermore, for both cases, the center-of-mass motion within each cycle is non-monotonic,
as  demonstrated by the center-of mass velocity in $y$-direction $v_\mathrm{com} = \sum_{i=1}^{N_b}v_{y,i}/N_b$ over a force period $T_f$,
 shown in Fig.~\ref{fig:3}(b,c) for forward and backward motion, respectively.
In particular the backward motion contains intervals of backward displacement followed by forward motion, leading to a negative net velocity  over a full period. 
The corresponding time-dependent actuation lengths \(l_{ij}\) are shown in Fig.~\ref{fig:3}(d,e)
which lag behind the force-actuation input from Eq.~(\ref{eq:fact}) for both forward and backward swimming.

Figure~\ref{fig:3}(f) demonstrates how the mean cell velocity
depends on force phase lag $\alpha$.
For $\alpha = 0$ the cell deformations are in phase and  do not break time reversal symmetry and thus lead to zero net velocity.
In contrast, for anti-phase actuation, $\alpha = \pi$, where one naively could expect again no net motion,
we observe a significant swimming speed in positive $y$ direction.
Overall, when scanning the whole $\alpha$ range, forward swimming is in general more favored, and occurs at higher velocity (up to $0.006v_0$), compared to backward swimming (up to $|0.004v_0|$).

Clearly, this behavior stems from the fact that our swimming cell is viscoelastic, where  
 the surrounding fluid provides viscous resistance, while the deformable cell surface introduces elastic restoring forces that are dynamically actuated by the active forces.
To investigate in more detail the viscoelastic response,
we explore for different force actuation strength $f$ and actuation period $T_f$
the dynamics of the actuation lengths $l_{ij}$ in response to the actuation forces $f_{ij}$.
Figure~\ref{fig:4}(a) shows for different combinations of $f$ and $T_f$
how the symmetrically actuated lengths $l_{12}$ and $l_{13}$ and the motion-perpendicular length $l_{23}$ respond differently to the corresponding forces $f_{12}, f_{13}$ and $f_{23}$.
The fact that forces and lengths are not in phase, leads to closed curves which enclose a certain area.
This effect is largest for the cells with the highest force amplitude in combination with the highest frequency (lowest $T_f$), as can be seen in the bottom left of Fig.~\ref{fig:4}(a),
 for the $l_{23}$-$f_{23}$ dynamics.
In contrast, for relatively weak force amplitude and large force period $T_f$, their dynamics is almost perfectly in phase.

This viscoelasticity is also responsible for the directional asymmetry observed in Fig.~\ref{fig:3}(a) where for \(\alpha=\pi/2\) swimming in the positive \(y\)-direction is faster than for \(\alpha=-\pi/2\) in the negative $y$-direction, and overall the non-trivial dependence of the cell speed on $\alpha$ from Fig.~\ref{fig:3}(f).

By fitting the lengths $l_{ij}(t)$ to sinusoidal curves, $\tilde{l}_{ij}\sim \sin(\omega t + \alpha_{ij} + \Delta_{ij})$, and comparing to the force actuation Eq.~(\ref{eq:fact}), we can determine the phase lags $\Delta_{ij}$. 
Figure~\ref{fig:4}(b) shows $\Delta_{12}$ (top) and $\Delta_{23}$ (bottom) depending on $T_f$ for different $f$.
The phase lag $\Delta_{23}$ is largest for largest $f$ and smallest $T_f$, and
increases monotonically with $f$ and decreases monotonically with $T_f$.
Interestingly, however, while the phase lag $\Delta_{12}$ decays with force period $T_f$, as expected, it increases with decreasing force amplitude.



\begin{figure}[bth]
\includegraphics[width=\columnwidth]{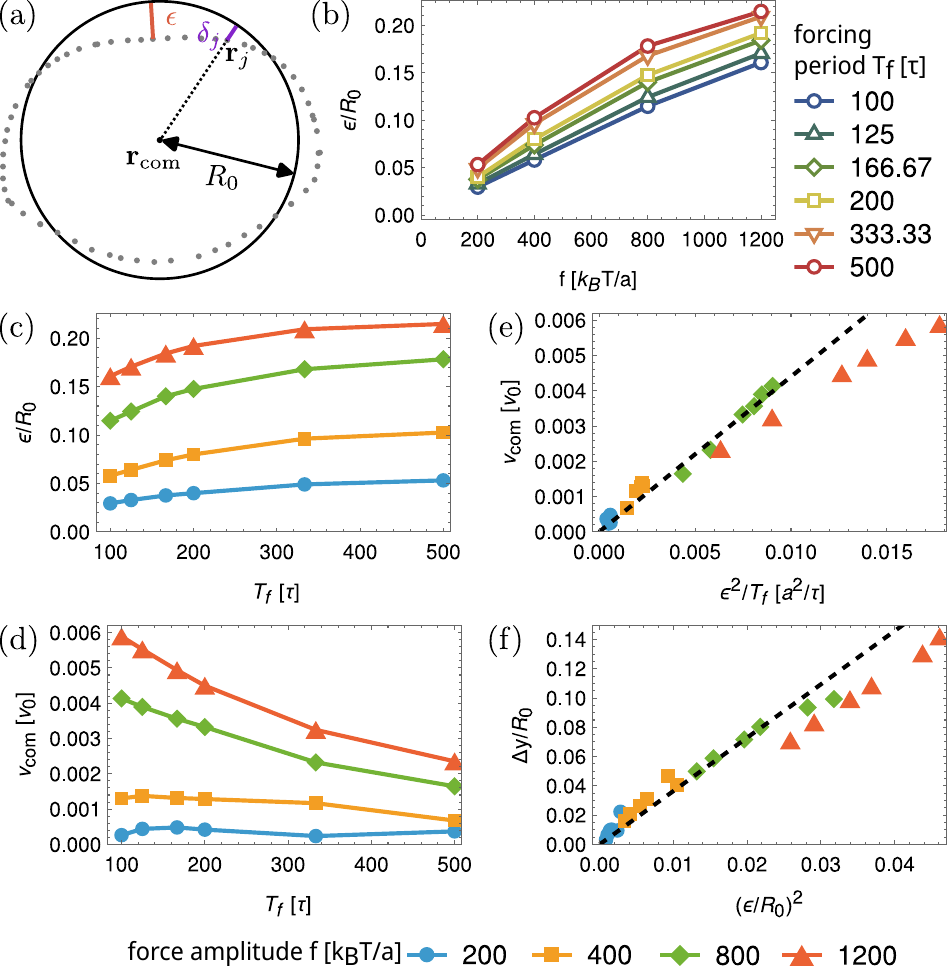}
\caption{\label{fig:5} (a) 2D sketch of deviation distance $\delta_j$ of a surface node located at $\mathbf{r}_j$ from its equilibrium position located at a distance $R_0$ from the center of mass of the cell $\mathbf{r}_\textrm{com}$, shown together with
the typical cell deformation amplitude $\epsilon$.
(b) Cell deformation strength $\epsilon$ depening on force actuation amplitude $f$ for different forcing periods $T_f$.
(c) Same data as in (b) but now shown depending on $T_f$ for different $f$.
(d) Cell center of mass velocity depending on $T_f$ for different $f$.
(e) Cell center of mass velocity depending on $\epsilon^2/T_f$ for different $T_f$ and $f$.
(f) Cell displacement $\Delta y$ over a stroke period depending on $\epsilon^2$.
}
\end{figure}

\subsection{Deformation-dependent cell speed}

So far, we have analyzed the variations in the actuation lengths $l_{ij}$, and we have not yet discussed the resulting overall cell deformation. Rather than quantifying all deformation modes, for example by expanding the surface deviations in spherical harmonics \cite{Bodor2020}, we introduce a simple shape parameter that characterizes the strength of the cell deformation. At each time step, we measure how far the position of each node $\mathbf{r}_j(t)$, $j=1,\dots,N_b$, deviates from the spherical reference shape. This deviation is given by $\delta_j(t) = ||\mathbf{r}_j(t)-\mathbf{r}_\textrm{com}(t)| - R_0|$, as illustrated in Fig.~\ref{fig:5}(a). We then determine the time- and node-averaged deviation $\langle \delta \rangle$. For the time average, we consider only the steady swimming behavior and discard the first forcing period \(T_f\) to eliminate transients, as discussed above.

To relate this average deviation to a typical deformation amplitude $\epsilon$, we consider sinusoidal deformation modes in a continuum representation. For a given mode number $m$ and amplitude $\epsilon$, the average absolute deviation is $\langle \delta_m\rangle = \frac{1}{2\pi}\int_0^{2\pi}\epsilon|\sin(m \phi)|\mathrm{d}\phi = 2\epsilon/\pi$. Motivated by this relation, we define the deformation amplitude as $\epsilon:=\frac{\pi}{2}\langle \delta \rangle$.

From now on, we fix \(\alpha=\pi/2\) and investigate how the actuation frequency \(\omega\) and amplitude \(f\) determine the cell deformation and swimming behavior. As expected, the mean deformation amplitude increases with the forcing amplitude \(f\) (Fig.~\ref{fig:5}(b)). For fixed \(T_f\), the deformation initially grows approximately linearly with \(f\), indicating a linear response regime, and then exhibits weaker-than-linear growth at larger amplitudes. We did not explore even larger amplitudes because in our discretized model very large deformations can lead to self-contact and unphysical surface self-intersections and cell collapse.

Similarly, increasing the actuation period \(T_f\)  gives the cell more time per stroke to deform, leading to larger deformations (Fig.~\ref{fig:5}(c)). This dependence is weaker and more nonlinear than the dependence on the force amplitude. For weak forcing, for example $f=200k_BT/a$ (blue curve), the force strength is insufficient to induce large deformations even at long actuation periods, despite the additional time available for deformation.

The maximum deformation we observe, $\epsilon\approx0.2R_0$, occurs for the largest force amplitude $f=1200k_BT/a$ and the largest period $T_f=500\tau$. This case also corresponds to the largest increase in surface area, $\Delta A=A-A_0$, where $A$ is the actual cell surface area and $A_0=4\pi R_0^2$ is the reference area. The relative area increase reaches up to $\Delta A/A_0\approx19\%$.

In Fig.~\ref{fig:5}(d), we show the dependence of the cell swimming speed on the actuation period $T_f$ for different actuation strengths $f$. In general, the swimming speed increases with force amplitude at a given actuation frequency, as expected. Overall, the highest speeds are achieved for the largest \(f\) in combination with the smallest $T_f$  (highest \(\omega\)), consistent with the notion that rapid, high-amplitude shape changes produce stronger propulsion \cite{Lauga2009a}.

The dependence on frequency at fixed amplitude is more intricate. For sufficiently large force amplitudes $f$, the speed decreases as the forcing period \(T_f\) increases (i.e., as \(\omega\) decreases). In contrast, at relatively small amplitudes the speed exhibits a nonmonotonic trend, i.e.\  it first increases with \(\omega\) and then decreases. This is a consequence of two competing effects: longer periods allow on the one hand larger deformations, which tend to increase the speed, while on the other hand it reduces the number of strokes the cell can perform per unit time, which also favors lower speeds.

Our results so far suggest that the cell speed increases with both deformation amplitude and actuation frequency. This is consistent with common microswimmer models, which predict, at least for sufficiently small deformations, a swimming speed that depends quadratically on the deformation amplitude and linearly on the frequency \cite{Lauga2009a}. This scaling was first obtained for the swimming Taylor sheet \cite{Taylor1951} and also applies to waving filaments such as sperm cells \cite{Lighthill1976}, rotating helical flagella \cite{Lauga2016}, squirming spheres \cite{Lighthill1952,Blake1971a}, collinear three-bead swimmers \cite{Najafi2004}, and the triangular swimmers discussed above \cite{Earl2007}.

To test this scaling for our cells, we plot in Fig.~\ref{fig:5}(e) the cell speed as a function of $\epsilon^2/T_f$ for all combinations of $f$ and $T_f$. Indeed, for most data points, the velocity increases linearly with $\epsilon^2/T_f$. Only for the largest deformations, obtained for $f=1200k_BT/a$ (Fig.~\ref{fig:5}(c)), do the velocities level off somewhat, similar to what has been observed, for example, for the high-amplitude Taylor sheet \cite{Sauzade2011}.

Finally, we discuss how far a cell moves over a single actuation stroke as a function of its deformation amplitude. Figure~\ref{fig:5}(f) shows, for all combinations of $f$ and $T_f$, the displacement $\Delta y$ of the cell center of mass over one stroke period $T_f$, normalized by the cell radius $R_0$. Since the time dependence is already accounted for by considering the displacement per stroke, the relevant quantity is the squared deformation amplitude, again normalized by the cell radius. The plot shows that, for large-amplitude deformations, the cell can undergo a substantial displacement per stroke, reaching up to $14\%$ of its radius in our simulations for $\epsilon/R_0 \approx 0.2$.

\section*{Discussion}

We have shown how spatially heterogeneous, non-reciprocal shape deformations induced by coordinated localized force dipole forces on the cell surface  lead to deformation-dependent cell swimming. 
The speed of amoeboid swimming cells has previously been discussed e.g.\ in Ref.~\cite{Campbell2017}, where it was found to be of the same order of magnitude as observed experimentally \cite{VanHaastert2011}, although it was not related to actuation frequency and deformation strength. Our work and shape analysis also relate to previous results for surface-area-conserving swimmers, which showed that the swimming speed increases linearly with excess area, again leading to substantial cell speeds which could be related to the swimming speed of the shape-deforming unicellular eukaryote \textit{Eutreptiella gymnastica} \cite{Farutin2013} . In contrast, for bleb-based swimming involving localized deformations of relatively small amplitude, cell deformation alone cannot account for swimming speeds   of migrating T-cells \cite{Alonso-Matilla2026}.

Overall it remains an open question to what extent swimming motility is relevant for cells in the body and, if so, whether non-reciprocal shape deformations play an important role. Adipocytes, or fat body cells, have been observed to move while undergoing dynamic shape deformations in the hemolymph of \emph{Drosophila} in vivo \cite{Franz2018}, a viscous fluid with a viscosity just above that of water \cite{Zabihihesari2018}. In Ref.~\cite{Andrieu2025}, these cell-shape changes were reported to be triggered by localized actin waves beneath the cell surface, leading to deformation and eventually migration. The authors showed that cell speed increases with deformation strength, quantified by the cell aspect ratio. While the detailed swimming mechanisms of these cells are not fully understood, non-reciprocal shape deformations have been proposed to contribute to their motion \cite{Andrieu2025}.

In Ref.~\cite{Andrieu2025}, the typical observed cell speed was $\approx 1\mu m / min$, for cells of typical size $R_0 \approx 30\mu m$ and a substantial deformation amplitude of about $\epsilon \approx 10 \mu m$, comparable to that of our highly deforming cells. The stroke period was estimated to be $T_f \approx 10 min$, resulting in a displacement per cycle of $\Delta y /R_0 \approx 0.3$. Indeed our simulation results are comparable in order of magnitude, reaching up to $\Delta y/R_0 \approx 0.14$. While real cells are more complex than our simple deformable microswimmers, our results show that non-reciprocal shape deformations could, in principle, account for a substantial part of the experimentally observed cell swimming speeds.

\section*{Conclusions}

We introduced a coarse-grained hydrodynamic model for deformable swimming cells actuated by localized force dipoles at the cell surface. We showed that out-of-phase actuation enables the cells to swim by performing non-reciprocal shape deformations, whose strength can be tuned through the active force amplitude and actuation frequency. The viscoelastic nature of the system gives rise to nontrivial phase lags between the applied forces and the deformation response. We found that the cell swimming speed increases approximately quadratically with deformation amplitude and inversely with actuation period, as expected for low-Reynolds-number swimming in simple viscous fluids.

Although our model is highly simplified, it produces swimming speeds comparable in order of magnitude to those reported for biological cells. In the future, it would be interesting to extend the model to describe specific swimming cells, such as immune cells or adipocytes, in more detail. In addition to complex shape deformations, other effects may be relevant to their swimming, including tangential membrane flows \cite{Aoun2020}, radial water influx \cite{Stroka2014}, and osmotically driven localized pressure gradients, as found in blebbing cells \cite{Paluch2013}.

\section*{Author contributions}
JP: Data Curation, Formal Analysis, Investigation, Methodology, Software, Validation, Writing – review \& editing;
JTB: Methodology, Software;
AZ: Conceptualization, Formal Analysis, Investigation, Methodology, Supervision, Writing – original draft, Writing – review \& editing; 

\section*{Conflicts of interest}
There are no conflicts to declare.

\section*{Data availability}
The data supporting the findings of this study are available
upon request from the corresponding author.


\section*{Acknowledgements}
We acknowledge Anna Franz for useful discussions, insights into the swimming of adipocytes and comments on the manuscript. 
The computational results have been achieved using the Austrian Scientific Computing (ASC) infrastructure.



\balance


\bibliography{references}
\bibliographystyle{rsc} 
\end{document}